\documentclass[twocolumn,aps,10pt,superscriptaddress,floatfix]{revtex4-2}

\usepackage{amsmath}
\usepackage{amssymb}
\usepackage{amsfonts}
\usepackage{graphicx}

\newcommand{\av}[1]{\bar{#1}}

\begin{document}

\title{Parametric stability and ponderomotive confinement of a laser-driven magnetized electron sheet}

\author{Charles H.-T. Wang}
\affiliation{Department of Physics, University of Aberdeen, Aberdeen AB24 3UE, United Kingdom}

\begin{abstract}
A strong uniform magnetic field confines electrons across it but not along it, in a laser focus as in a Penning-Malmberg trap. We study this problem for a dense electron sheet held by a field of 1000~T on the magnetic node of a relativistic laser standing wave, a regime between trap and laser-plasma physics proposed for detecting the Unruh effect. The space charge of a finite sheet acts in its own plane, where it lengthens the sheet and, crossed with the magnetic field, moves the electrons off the node. We find in addition that an axial drift breaks the half-period symmetry of the drive and opens a band of parametric instability around a drive strength of 1.1, which every electron crosses on the rise and fall of the pulse and which removes electrons with more than about 10~keV of axial energy. Simulations of the sheet as interacting charged patches show that two weak auxiliary beams acting as ponderomotive end caps, an optical counterpart of the electrostatic end caps of a Penning-Malmberg trap, with the sheet created 1.5~ps before the peak, confine $3\times10^7$ electrons to within 15\% of the sheet length with 99.5\% of the on-node drive. At the full charge of $3\times10^8$ electrons and a peak drive of 1.30, walls of 100~keV hold the sheet but 3\% of the electrons are lost. Lowering the peak drive to 1.0 avoids the unstable band: the full charge is held with no loss and 96\% of the on-node drive, giving about three Unruh excitations per pulse at 59\% of the pulse energy, with walls of about 1~J. The instability applies to any parametrically stabilized system ramped through its resonance, and ponderomotive end caps switchable within picoseconds may serve magnetized electron and positron plasmas in kilotesla experiments. Confinement beyond the 6~ps simulated, the fast fields of the wall beams and the Landau excitation left by the motion of the sheet remain open.
\end{abstract}

\maketitle

\section{Introduction}

Magnetic confinement of electrons is one of the most productive techniques of modern physics. In a Penning trap a single electron can be held essentially at rest for long periods \cite{Dehmelt1990, Brown1986}, a counterpart of the radio-frequency trap for ions \cite{Paul1990}; its cyclotron motion, cooled to the quantum ground state, becomes a quantum cyclotron whose Fock states can be observed one jump at a time \cite{Peil1999}, and its magnetic moment is now the most precisely measured property of an elementary particle, a stringent test of quantum electrodynamics and a source of the fine-structure constant \cite{Hanneke2008, Fan2023}. A one-positron quantum cyclotron has now been realized as well, opening a comparison of the electron and positron moments as a test of CPT symmetry \cite{Myers2026}. With many electrons the same geometry, a uniform field along $z$ with electrostatic end caps, confines pure electron plasmas \cite{Malmberg1975}. These single-component plasmas reach thermal equilibrium, can be cooled to correlated liquids and crystals \cite{Dubin1999}, and have become a laboratory for the physics of nonneutral plasmas \cite{Davidson2001}, in which the density is bounded by the Brillouin limit $n_B=\epsilon_0B^2/2m$ set by the balance of space charge and magnetic confinement \cite{Brillouin1945}. Trap-based techniques of this kind now accumulate, cool and compress positrons and antiprotons \cite{Danielson2015}, and they made possible the production of cold antihydrogen \cite{Amoretti2002} and its trapping \cite{Andresen2010}, followed in recent years by the laser cooling of trapped antihydrogen \cite{Baker2021}, its accumulation in numbers above $10^4$ by sympathetic cooling of the positrons \cite{Akbari2025}, the first observation of the effect of gravity on antimatter \cite{Anderson2023}, and the laser cooling of positronium \cite{Shu2024}.

Intense light acts on free electrons in a different way. A spatially varying laser intensity pushes electrons down its gradient through the ponderomotive force \cite{Kibble1966, Bucksbaum1987}; a standing wave diffracts them \cite{Kapitza1933, Freimund2001}; and a focused continuous-wave laser can now shape the phase of an electron beam in a microscope \cite{Schwartz2019, Petrov2026}. At relativistic intensities, now reached at petawatt facilities worldwide \cite{Danson2019}, an electron is driven close to the speed of light within a single optical cycle \cite{Mourou2006}. This is the basis of laser-plasma accelerators \cite{Esarey2009}, which have produced electron beams of up to 10~GeV \cite{Gonsalves2019, Aniculaesei2024}, and of strong-field quantum electrodynamics \cite{DiPiazza2012}, in which the radiation reaction on electrons colliding with an intense laser pulse has now been observed \cite{Cole2018, Poder2018}; in a standing wave the motion of an electron shows ponderomotive trapping at the nodes, uphill acceleration and chaos \cite{Bauer1995, Kaplan2005, Gonoskov2014}. Magnetic fields strong enough to compete with these forces are also becoming available: laser-driven coils reach kilotesla fields \cite{Fujioka2013}, with which relativistic electron beams have been guided through dense matter \cite{BaillyGrandvaux2018} and whose effect on relativistic laser-plasma interactions is now being mapped out \cite{Weichman2022}, electromagnetic flux compression has produced 1200~T indoors \cite{Nakamura2018}, and imposed fields of tens of tesla already change the outcome of laser-driven implosions \cite{Chang2011}.

The combination of the two, a dense sheet of electrons driven relativistically by a laser standing wave while it is held by a strong uniform magnetic field, lies between trap physics and laser-plasma physics. It was proposed in Ref.~\cite{Wang2026} as a detector of the Unruh effect \cite{Unruh1976, Crispino2008}, which has not been observed for a truly accelerated detector, although a timelike analogue has recently been demonstrated with a trapped ion \cite{Luo2025}. The scheme uses the Landau levels of electrons held on the magnetic node of a CO$_2$-laser standing wave by a field of 1000~T. The node is unstable for a free electron and is stabilized by the uniform field only within bands of a Hill equation \cite{Magnus1966}, much as the Paul trap stabilizes an ion within the bands of the Mathieu equation \cite{Paul1990}, but here at a drive strength $a=1.30$ and on the timescale of a 3~ps pulse. A sheet of $3\times10^8$ electrons at $n=10^{24}$~m$^{-3}$, about a fifth of the Brillouin density $n_B=4.9\times10^{24}$~m$^{-3}$ at 1000~T and far denser than the plasmas of conventional traps, was estimated to give about 10 excitations per pulse.

As in a Penning-Malmberg trap, the field confines the electrons across it but not along it. Reference~\cite{Wang2026} listed the axial confinement of the electrons among the requirements still to be met, noting that the ponderomotive push of the focus leaves them with $0.05c$ to $0.4c$ along the field, and it treated the space charge of the sheet only across the sheet, as for a sheet of infinite extent. The usual remedy, electrostatic end caps, cannot act on picosecond timescales or against the ponderomotive push of the focus. The question is therefore one of the confinement of a dense, relativistically driven, finite electron plasma in a strong magnetic field, and its answers bear on any experiment that combines intense lasers with magnetically held electrons.

Here we address it in two parts: the parametric stability of the node against axial motion, and the ponderomotive confinement of the sheet along the field. Section~\ref{sec-model} states the model. Section~\ref{sec-forces} gives the fields of the finite sheet in its own plane, which both lengthen the sheet and move its electrons off the node. Section~\ref{sec-loss} shows that axial motion itself destabilizes the node: a drift along the field breaks the symmetry that keeps the half-frequency point of the Hill equation marginal and opens a band of parametric instability, which limits the axial energy to about 10~keV while the pulse is strong. Section~\ref{sec-walls} presents a confinement scheme in which two weak auxiliary beams act as ponderomotive end caps, an optical counterpart of the electrostatic end caps of a Penning-Malmberg trap, and tests it in simulations that include the space charge and the focal profile. Section~\ref{sec-lower} restores parametric stability by keeping the peak drive below the unstable band. Sections~\ref{sec-readout} and \ref{sec-other} discuss the transfer to a static trap and the other methods we examined, and Sec.~\ref{sec-limits} the limits of the results.

\section{Model}
\label{sec-model}

Two counter-propagating beams along $x$, linearly polarized along $z$, form the standing wave
\begin{eqnarray}
E_z &=& E_L(t)\,g(y,z)\cos(k_Lx)\sin(\omega_Lt),
\nonumber\\
B_y &=& \frac{E_L(t)}{c}\,g(y,z)\sin(k_Lx)\cos(\omega_Lt),
\label{standing}
\end{eqnarray}
in the uniform field $\vec B_0$ along $z$. The drive strength is $A(t)=eE_L(t)/mc\,\omega_L$, with a Gaussian envelope of 3~ps (90 laser cycles) full width at half maximum and peak value $a$. The focal profile is $g=\exp[-(y^2+z^2)/w_0^2]$ with $w_0=0.5$~mm, or $g=1$ (plane wave); with the profile we include the field $B_x=(E_L/c\,k_L)\,\partial_yg\cos(k_Lx)\cos(\omega_Lt)$ required by Faraday's law, and omit the component $E_x$, of relative order $1/k_Lw_0$, which vanishes on the node. We use the design point of Ref.~\cite{Wang2026}: wavelength $10~\mu$m, $a=1.30$, $B_0=1000$~T, so that $\omega_c/\omega_L=0.934$ with $\omega_c=eB_0/m$, and a sheet of density $n=10^{24}$~m$^{-3}$, $0.2~\mu$m thick in $x$, $16~\mu$m wide in $y$ and $100~\mu$m long in $z$, holding $N=3.2\times10^8$ electrons. We refer to this as full charge and consider also 10\% and 1\% of it at the same size.

The sheet is represented by a single layer of charged patches on a grid in $y$ and $z$ (400 patches of $2~\mu$m, and 900 or 1600 for the checks). Each patch moves as an electron under the full relativistic Lorentz force of the fields above and under the Coulomb force of all the others. The mutual force is evaluated in the frame moving with the mean axial velocity, so that it contains both the electric repulsion and the magnetic attraction of the parallel currents, and is softened over half a patch. The sheet starts at rest on the node and is followed to 135 cycles (4.5~ps) after the peak of the pulse.

As a measure of what an electron receives we use the exposure $\int A^2\cos^2(k_Lx)\,dt/\int A^2dt$, which is 1 for an electron that stays on the node. It does not include the factor $g^2$, which lowers it by at most 2\% at the ends of the sheet.

\section{Fields of the finite sheet}
\label{sec-forces}

Two effects act along $z$. The ponderomotive potential of the focus, $(\av\gamma-1)mc^2\approx0.3\,mc^2=150$~keV on axis, pushes the electrons outwards. And the sheet repels itself. Reference~\cite{Wang2026} included the space charge across the sheet, through a term $-\omega_p^2/\gamma$ in the stability equation; for the finite sheet the field in its own plane does not vanish. The sheet carries $\sigma=net=0.032$~C/m$^2$ and 51~pC, and the closed-form potential of a uniform rectangle gives the values of Table~\ref{tab-charge}.

The in-plane field has two consequences. Along $z$ nothing balances it, and the sheet lengthens. Along $y$ it is crossed with $\vec B_0$ and moves the electrons along $x$, off the node, in opposite directions on the two sides of the midline; since the standing wave weakens the magnetic restoring force, the displacement is larger than the free drift $E_y/B_0$ would give (by a factor 4.8 for a constant drive at the design point). Both effects scale with $\sigma$ and grow with the time for which the sheet exists before the pulse. If the uniform sheet is created 135 cycles before the peak and left free in the plane wave, the simulation gives a length of $880~\mu$m at the peak and a mean exposure of 0.53 at full charge, $274~\mu$m and 0.92 at 10\%, and an exposure of 0.997 at 1\%.

\begin{table}[b]
\caption{Space-charge fields of the sheet ($0.2\times16\times100~\mu$m$^3$) at three values of its charge. $\Phi_c$: potential at the centre. $E_z$: at three quarters of the half-length. $E_y$: at half the half-width. Last row: excitations by the Unruh effect per pulse, scaled from the 10 of Ref.~\cite{Wang2026} in proportion to $N$.}
\label{tab-charge}
\begin{ruledtabular}
\begin{tabular}{lccc}
Charge & 100\% & 10\% & 1\% \\
\hline
$N$ & $3.2\times10^8$ & $3.2\times10^7$ & $3.2\times10^6$ \\
$\Phi_c$ (kV) & 32.5 & 3.25 & 0.325 \\
$E_z$ (V/m) & $3.0\times10^8$ & $3.0\times10^7$ & $3.0\times10^6$ \\
$E_y$ (V/m) & $6.3\times10^8$ & $6.3\times10^7$ & $6.3\times10^6$ \\
Excitations & 10 & 1 & 0.1 \\
\end{tabular}
\end{ruledtabular}
\end{table}

\section{Parametric instability of the node for drifting electrons}
\label{sec-loss}

\begin{figure}[tb]
\includegraphics[width=\linewidth]{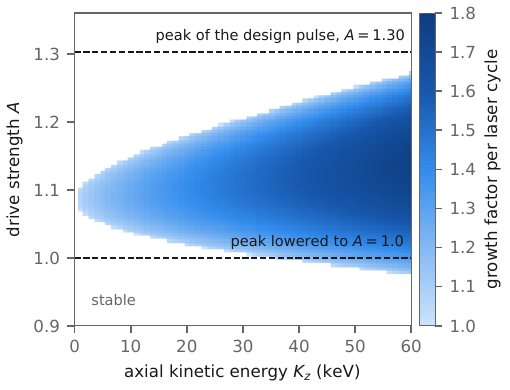}
\caption{Growth factor per laser cycle of a displacement from the node, from the Floquet multipliers of Eq.~(\ref{eq-xlin}) at constant drive $A$ and $B_0=1000$~T, against the axial kinetic energy of the electron. White: stable. A pulse that peaks at $A=1.30$ crosses the unstable band on its rise and on its fall; one that peaks at $A=1.0$ meets it only above 35~keV.}
\label{fig-band}
\end{figure}

The parametric stability analysis of Ref.~\cite{Wang2026} is for an electron with no mean velocity along $z$. We now allow a drift. On the node the canonical momentum along $z$ is conserved, so that $p_z/mc=u_d-A\cos\omega_Lt$ with $u_d$ the drift momentum, and a small displacement $x$ from the node obeys
\begin{equation}
\frac{d}{dt}\Big(\gamma_0\frac{dx}{dt}\Big)=\frac{\omega_L^2A^2\cos^2\omega_Lt-\omega_L^2A\,u_d\cos\omega_Lt-\omega_c^2}{\gamma_0}\,x,
\label{eq-xlin}
\end{equation}
with $\gamma_0=[1+(u_d-A\cos\omega_Lt)^2]^{1/2}$. For $u_d=0$ this is the Hill equation of Ref.~\cite{Wang2026} written in laboratory time: its coefficients have the period $\pi/\omega_L$, and for constant $A$ at 1000~T the motion is a stable oscillation whose frequency $\Omega$, obtained from the Floquet multipliers, falls from $\omega_c=0.93\,\omega_L$ at $A=0$ through $0.5\,\omega_L$ at $A=1.09$ to $0.33\,\omega_L$ at $A=1.30$. At $\Omega=\omega_L/2$ the trace of the monodromy matrix over $2\pi/\omega_L$ touches $-2$ but does not pass it, and nothing grows. A drift adds terms of period $2\pi/\omega_L$, both explicitly and through $\gamma_0$. These drive the oscillation at half their frequency, and the marginal point opens into a band of period-doubling instability \cite{Magnus1966} around $A=1.1$ (Fig.~\ref{fig-band}). For $u_d$ corresponding to 20~keV the band extends from $A=1.02$ to 1.18, with growth by up to a factor 1.4 per laser cycle. At $A=1.30$ the node remains stable up to 76~keV.

A pulse with $a=1.30$ therefore takes every electron through the band twice, about 20 cycles before and after the peak. Integrating the growth rate over the Gaussian envelope gives the amplification of an initial displacement in Table~\ref{tab-res}. The electrons of a sheet are typically 0.1 to $0.3~\mu$m from the node (Sec.~\ref{sec-walls}) and are lost when they reach about $\lambda/4=2.5~\mu$m, where the electric field of the standing wave vanishes. The axial energy must therefore stay below roughly 10~keV while $A$ is near 1.1.

A direct integration of the full equations of motion of one electron in the plane wave, without space charge, agrees. Started $0.1~\mu$m from the node 45 cycles before the peak, the electron stays within $0.5~\mu$m for axial energies up to 3~keV and within $0.8~\mu$m at 10~keV. At 20~keV it moves out to $3.5~\mu$m, acquires 300~keV of energy transverse to $\vec B_0$, and its exposure falls to 0.6; its axial energy also changes by tens of keV. Such an electron is lost to the measurement twice over, since its Landau excitation is of order $10^6$ quanta.

\begin{table}[b]
\caption{Parametric loss from the node for an electron of axial kinetic energy $K_z$ in a pulse with $a=1.30$: range of the drive $A$ that is unstable, number of laser cycles spent in it on one passage, and amplification of a displacement from the node after both passages (linear theory, Eq.~(\ref{eq-xlin}), with the growth rate integrated over the envelope).}
\label{tab-res}
\begin{ruledtabular}
\begin{tabular}{lccc}
$K_z$ (keV) & Unstable $A$ & Cycles & Amplification \\
\hline
1 & 1.07--1.10 & 1.8 & 1.2 \\
3 & 1.06--1.11 & 3.2 & 2 \\
5 & 1.05--1.12 & 4.1 & 3 \\
10 & 1.04--1.14 & 6.2 & 12 \\
20 & 1.02--1.18 & 9.4 & 160 \\
30 & 1.01--1.20 & 12 & 2600 \\
\end{tabular}
\end{ruledtabular}
\end{table}

This bears on Ref.~\cite{Wang2026}, where axial speeds of $0.05c$ to $0.4c$ (0.6 to 46~keV) after the pulse were quoted for single electrons in the focus. Those that reach 10~keV before the drive has fallen below $A\approx1$ are not held on the node. The requirement on the axial confinement is thus not only that the electrons remain in the field region for the readout, but that they are kept slow during the pulse.

\section{Ponderomotive confinement: late creation and walls}
\label{sec-walls}

\textit{Late creation.} If the sheet is created 45 cycles (1.5~ps) before the peak instead of 135, it has less time to lengthen and to drift before the pulse is strong. In the plane wave the exposure rises to 0.993 at 10\% charge and to 0.93 at full charge. The lengthening is not stopped: at 10\% charge the sheet is $121~\mu$m long at the peak and $358~\mu$m at the end of the run.

\textit{Walls.} Two auxiliary beams cross the axis just beyond the two ends of the sheet, polarized along $\vec B_0$ so that they do not drive the cyclotron motion directly. An electron is pushed out of each beam by its ponderomotive force, and the pair acts as two ponderomotive walls: optical end caps that confine the sheet along the field, as the electrostatic end caps of a Penning-Malmberg trap do on longer timescales. In the simulation each wall has the cycle-averaged potential $U_w\exp[-(z\mp z_w)^2/w^2]$, with $z_w=70~\mu$m and $w=15~\mu$m, constant in time, and enters through the force $-\gamma^{-1}\partial_z$ of this potential; $U_w=a_w^2mc^2/4$ for a beam of strength $a_w$.

\begin{figure*}[tb]
\includegraphics[width=0.9\linewidth]{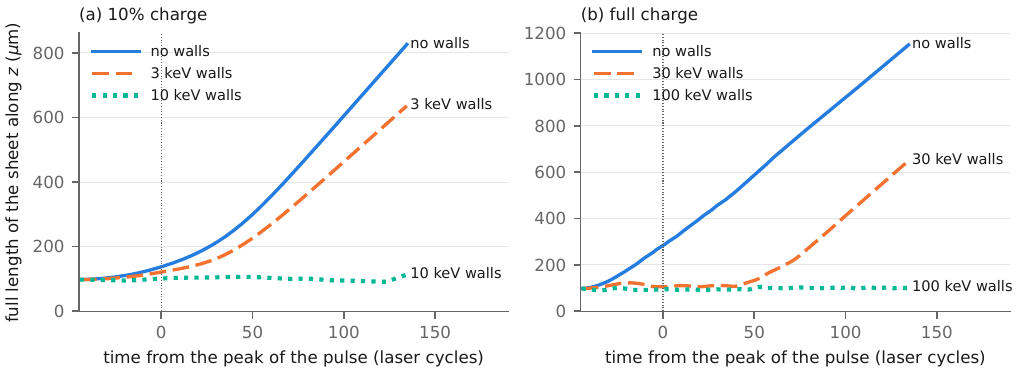}
\caption{Full length of the sheet along $z$, averaged over each laser cycle, for a sheet created 45 cycles before the peak of the pulse in the focused standing wave ($w_0=0.5$~mm), without walls and with ponderomotive walls of two heights at $z=\pm70~\mu$m. (a) 10\% of the charge of Ref.~\cite{Wang2026}. (b) Full charge. Simulations with 400 patches.}
\label{fig-length}
\end{figure*}

The results are in Table~\ref{tab-wall} and Fig.~\ref{fig-length}. Against the space charge alone, walls of 3~keV hold the sheet at 10\% charge within 10\% of its length and leave the electrons with a mean axial energy of 0.03~keV. With the focal profile this is no longer enough. The push of the focus by itself, on a sheet of negligible charge, lengthens the sheet to $514~\mu$m by the end of the run and gives the electrons 3.5~keV on average and up to 10~keV; together with the space charge at 10\% the figures are $826~\mu$m, 6~keV and 29~keV. Walls of 3~keV then leak. Walls of 10~keV hold the sheet: its length is $101~\mu$m at the peak and $113~\mu$m at the end of the run, the exposure is 0.995 with all of the charge above 0.9, and the electrons are left with 1~keV on average and at most 4~keV, below the limit of Sec.~\ref{sec-loss}. Higher walls give no improvement; at 100~keV they compress the sheet to $80~\mu$m at the peak and the fastest electrons leave with 20~keV.

\begin{table}[t]
\caption{Simulation of the uniform sheet created 45 cycles before the peak of the pulse, without and with ponderomotive walls of height $U_w$ at $z=\pm70~\mu$m (400 patches; $a=1.30$). $L_{\rm peak}$, $L_{\rm end}$: full length along $z$ at the peak and 135 cycles after it (initially $98~\mu$m between patch centres). Exposure: mean over the charge. $K_z$: axial kinetic energy at the end of the run, mean and (in brackets) maximum. In the first row with the focal profile the charge is $10^{-4}$ of the full value.}
\label{tab-wall}
\begin{ruledtabular}
\begin{tabular}{lcccc}
$U_w$ & $L_{\rm peak}$ & $L_{\rm end}$ & Exposure & $K_z$ \\
(keV) & ($\mu$m) & ($\mu$m) &  & (keV) \\
\hline
\multicolumn{5}{l}{10\% charge, plane wave (space charge only)} \\
0 & 121 & 358 & 0.993 & 0.5 (3.4) \\
3 & 108 & 104 & 0.993 & 0.03 (1) \\
\hline
\multicolumn{5}{l}{10\% charge, focal profile} \\
0, no charge & 113 & 514 & 1.000 & 3.5 (10) \\
0 & 137 & 826 & 0.995 & 6 (29) \\
3 & 121 & 636 & 0.995 & 3.3 (17) \\
10 & 101 & 113 & 0.995 & 1.0 (3.8) \\
30 & 91 & 97 & 0.994 & 0.6 (3.9) \\
100 & 80 & 99 & 0.993 & 1.3 (20) \\
\hline
\multicolumn{5}{l}{Full charge, focal profile} \\
0 & 282 & 1149 & 0.90 & 27 (106) \\
30 & 105 & 650 & 0.97 & 3.2 (85) \\
100 & 95 & 100 & 0.97 & 3.5 (19) \\
200 & 89 & 112 & 0.95 & 6 (69) \\
\end{tabular}
\end{ruledtabular}
\end{table}

\textit{Axial stability at 10\% charge.} With late creation and walls of 10~keV the sheet is confined along $z$ throughout the simulation, from its creation 1.5~ps before the peak to 4.5~ps after it, with the push of the focus and the space charge both acting. Its full length stays between 91 and $113~\mu$m at every instant, within 15\% of the initial $98~\mu$m; it does not grow steadily but oscillates slightly as the electrons move between the walls. The mean distance from the node never exceeds $0.20~\mu$m, and every electron receives an exposure above 0.99. Along $y$ the sheet widens from 14 to about $37~\mu$m while the pulse is on, because an electron held away from its guiding centre $X$ by the standing wave moves along $y$ ($p_y=-eB_0(x-X)$ by the conserved canonical momentum); once the pulse has passed the width no longer changes. A run with 900 patches gives the same behaviour (length between 92 and $119~\mu$m, exposure 0.994, axial energies of 1.0~keV on average and 4.3~keV at most). The largest axial energy is well below the height of the walls, so no electron is able to cross them, and the confinement should persist for as long as the walls are on. A wall of 10~keV corresponds to $a_w=0.28$, an intensity of about $10^{15}$~W/cm$^2$ at the CO$_2$ wavelength, a few per cent of that of the main pulse. At this charge the yield is about one excitation per pulse.

\textit{Full charge.} The same scheme holds the sheet at full charge if the walls are raised to 100~keV. With 400 patches the length stays between 90 and $105~\mu$m throughout the run and the mean exposure is 0.97. Walls of 30~keV hold the sheet up to the peak but it escapes afterwards; walls of 150 to 300~keV hold the length but lower the exposure (0.96 to 0.93). Repeating the 100~keV case with 900 and with 1600 patches gives mean exposures of 0.954 and 0.950, with 97\% and 98\% of the charge above 0.9, and mean axial energies of 3.7 and 4.1~keV, so the mean values have converged. The finer grids also resolve a group of electrons that the coarse one misses: those at the two ends of the sheet, which the strong walls drive inwards at 20 to 60~keV before the peak. They are lost from the node by the resonance of Sec.~\ref{sec-loss} and heated to 300--650~keV transverse to $\vec B_0$. They amount to 3\% of the charge with 900 and with 1600 patches. Their axial energy reaches 51 and 115~keV on the two grids, and in the finest run one patch on each side, 0.12\% of the charge, crosses the wall and leaves. Two reservations apply: a wall of 100~keV needs $a_w=0.9$, comparable to the main pulse, for which the weak-beam form of the wall force used here is only indicative; and the sheet widens along $y$ from 14 to about $100~\mu$m during the pulse.

\textit{Both elements are needed.} If the sheet is created 135 cycles before the peak, the walls still hold its length but the exposure falls to 0.91 at 10\% charge (plane wave): the sheet stays dense, so the field in its plane along $y$ keeps its strength and has more time to move the electrons off the node.

\section{Restoring parametric stability with a lower peak drive}
\label{sec-lower}

The unstable band of Fig.~\ref{fig-band} lies between $A\approx1.0$ and 1.25. A pulse whose peak stays below it never crosses it. Table~\ref{tab-lower} gives, for several peak values $a$, the lowest axial energy that is unstable anywhere in the pulse, together with the cost: the excitation by the Unruh effect per electron, obtained by integrating the electromagnetic rate of Ref.~\cite{Wang2026} over the envelope at fixed $B_0=1000$~T, and the pulse energy, which scales as $a^2$. (Our evaluation of that rate reproduces the values $U(\pm\omega_c)=2.14$ and $0.054$ and the excitation of $2.5\times10^{-8}$ per electron quoted there for $a=1.30$.) At $a=1.0$ the node is stable for all axial energies below 36~keV, the excitation per electron is 33\% of its value at $a=1.30$, and the pulse energy is 59\%. The Unruh temperature at the peak, proportional to the proper acceleration $a c\,\omega_L$, falls from 298 to 229~K.

\begin{table}[b]
\caption{Effect of the peak drive $a$ at $B_0=1000$~T. $K_z^{\min}$: lowest axial kinetic energy for which the node is unstable at some drive $A\le a$ (from the map of Fig.~\ref{fig-band}, in steps of 1~keV up to 60~keV). Excitation: by the Unruh effect per electron in the 3~ps pulse, relative to $a=1.30$. Energy: pulse energy relative to $a=1.30$.}
\label{tab-lower}
\begin{ruledtabular}
\begin{tabular}{lccc}
$a$ & $K_z^{\min}$ (keV) & Excitation & Energy \\
\hline
1.30 & 1 & 1 & 1 \\
1.10 & 1 & 0.49 & 0.72 \\
1.05 & 6 & 0.40 & 0.65 \\
1.02 & 20 & 0.36 & 0.61 \\
1.00 & 36 & 0.33 & 0.59 \\
0.95 & $>60$ & 0.26 & 0.53 \\
0.90 & $>60$ & 0.21 & 0.48 \\
\end{tabular}
\end{ruledtabular}
\end{table}

The simulations confirm that the loss disappears (Table~\ref{tab-lowsim}). At full charge with walls of 100~keV and 900 patches, the grid on which 3\% of the charge was lost at $a=1.30$, no electron is lost at $a=1.0$ or at $a=0.9$: every electron receives an exposure of at least 0.90, the mean is 0.96, the length stays between 90 and $107~\mu$m throughout the run, and the largest axial energy is 29~keV, far below the walls. Even without walls no electron is lost at $a=1.0$, although the sheet then lengthens to $300~\mu$m by the peak and most of it has left by the end of the run; the walls are still needed to hold it. Walls of 60~keV ($a_w=0.69$) are sufficient at $a=1.0$, with the length between 98 and $117~\mu$m, a mean exposure of 0.96 and axial energies of at most 23~keV; 30~keV is again too low. Both wall heights were repeated with 1600 patches, the grid on which some charge escaped at $a=1.30$: the results are unchanged (mean exposures 0.956 and 0.958, at least 0.90 for every electron, axial energies of at most 28 and 34~keV), and all of the charge remains between the walls to the end of the run. At 10\% charge with walls of 10~keV the results at $a=1.0$ and 0.9 are as good as at $a=1.30$, with axial energies below 3~keV.

\begin{table}[t]
\caption{Simulations with a lower peak drive $a$ (focal profile, sheet created 45 cycles before the peak, walls of height $U_w$ at $z=\pm70~\mu$m). $N_p$: number of patches. $L$: range of the full length over the whole run. Exposure: mean and minimum over the charge. Lost: fraction of the charge with more than 50~keV of energy transverse to $\vec B_0$ at the end. The rows with $a=1.30$ are repeated from Sec.~\ref{sec-walls} for comparison.}
\label{tab-lowsim}
\begin{ruledtabular}
\begin{tabular}{lccccc}
$a$ & $U_w$ & $N_p$ & $L$ & Exposure & Lost \\
 & (keV) &  & ($\mu$m) & mean (min) &  \\
\hline
\multicolumn{6}{l}{Full charge} \\
1.30 & 100 & 900 & 91--122 & 0.954 (0.63) & 3.3\% \\
1.00 & 100 & 900 & 90--107 & 0.960 (0.90) & 0 \\
0.90 & 100 & 900 & 90--109 & 0.955 (0.90) & 0 \\
1.00 & 60 & 900 & 98--117 & 0.962 (0.93) & 0 \\
1.00 & 100 & 1600 & 91--108 & 0.956 (0.90) & 0 \\
1.00 & 60 & 1600 & 99--121 & 0.958 (0.93) & 0 \\
1.00 & 30 & 900 & 99--1156 & 0.963 (0.93) & 0 \\
1.30 & 0 & 400 & 98--1152 & 0.900 (0.56) & 34\% \\
1.00 & 0 & 400 & 98--1654 & 0.969 (0.94) & 0 \\
\hline
\multicolumn{6}{l}{10\% charge} \\
1.30 & 10 & 400 & 91--113 & 0.995 (0.99) & 0 \\
1.00 & 10 & 400 & 92--108 & 0.996 (0.99) & 0 \\
0.90 & 10 & 400 & 90--109 & 0.996 (0.99) & 0 \\
\end{tabular}
\end{ruledtabular}
\end{table}

The two ways of meeting the limit of Sec.~\ref{sec-loss} can now be compared. At $a=1.30$ the sheet must be kept slow, which the walls achieve only at reduced charge: 10\% of the charge with walls of 10~keV gives about one excitation per pulse. At $a=1.0$ the full charge can be held, and with $3.2\times10^8$ electrons at one third of the excitation per electron the yield is about three excitations per pulse, for 59\% of the pulse energy. The lower drive is therefore the better choice on these figures, with two qualifications: the walls of 60 to 100~keV are then comparable in strength to the main beams, so that the weak-beam model of the walls is only indicative, and the other properties of the design point established in Ref.~\cite{Wang2026} for $a=1.30$, in particular the reversibility of the parametric excitation of the Landau levels, have not been re-examined at $a=1.0$.

\textit{Energy of the wall beams.} Although the walls are strong, their focus is small. A wall with the profile used here is a Gaussian beam of waist $W=\sqrt2\,w=21~\mu$m, crossing the sheet along $y$; its Rayleigh length, $141~\mu$m, covers the width that the sheet reaches. At the CO$_2$ wavelength the peak intensity is $a_w^2\times1.37\times10^{16}$~W/cm$^2$ with $U_w=mc^2[(1+a_w^2/2)^{1/2}-1]$, and held for the 6~ps of the simulation each wall needs 0.05~J at 10~keV, 0.29~J at 60~keV and 0.50~J at 100~keV (Table~\ref{tab-energy}). The two walls of 60~keV therefore add 0.6~J to the 86~J of the two main beams at $a=1.0$, less than 1\%, and the lower drive keeps its saving in pulse energy. The same formulas give 73~J per main beam at $a=1.30$, against the 70~J of Ref.~\cite{Wang2026}. The walls cannot, however, be held for the readout: at 60~keV a microsecond would need 48~kJ per wall, which is why a static well has to take over (Sec.~\ref{sec-readout}). If the wall beams have the wavelength and polarization of the main beams, the fields of the two interfere where they overlap; a different line of the CO$_2$ laser would make the cross term oscillate at the difference frequency and average out. This has not been modelled.

\begin{table}[b]
\caption{Energy of the two wall beams, each a Gaussian beam of waist $21~\mu$m at $10~\mu$m wavelength held for 6~ps, compared with the two main beams ($w_0=0.5$~mm, 3~ps).}
\label{tab-energy}
\begin{ruledtabular}
\begin{tabular}{lcccc}
$a$ & $U_w$ (keV) & Walls (J) & Main beams (J) & Ratio \\
\hline
1.30 & 10 & 0.09 & 146 & 0.1\% \\
1.30 & 100 & 1.0 & 146 & 0.7\% \\
1.00 & 60 & 0.58 & 86 & 0.7\% \\
1.00 & 100 & 1.0 & 86 & 1.2\% \\
\end{tabular}
\end{ruledtabular}
\end{table}

\section{Readout}
\label{sec-readout}

After the pulse the electrons must be kept in the field region for the radiative decay, $\tau_U\approx1~\mu$s, far longer than the simulation. A static potential well along $\vec B_0$, as in a Penning trap \cite{Rogers1988,Brown1986}, can take over from the walls. Its depth must exceed the axial energy of the electrons. Without walls that is up to tens of keV; with walls of 10~keV at 10\% charge it is at most 4~keV in the simulation, so a well of several kilovolts is sufficient. At full charge and $a=1.0$ the largest axial energy is 34~keV with walls of 60~keV and 99~keV without walls, so the static well must be some 40~kV deep with walls and about 100~kV without. Since at $a=1.0$ no electron is lost from the node even without walls, the main role of the walls at the lower drive is to keep the sheet compact and slow, which sets this depth. The well should be flat over the sheet with confining potentials at the two ends only, as in the traps used for non-neutral plasmas \cite{Malmberg1975}: the radial field of a quadrupole well would make the electrons circle the trap axis at the magnetron frequency and carry the sheet out of the node plane if the well is present before the pulse. The shift of the cyclotron frequency by such a well is negligible ($1.4\times10^{-7}\,\omega_c$ even for 50~kV across 1~mm). The transfer from the walls to the static well has not been simulated.

\section{Other methods}
\label{sec-other}

We also examined the following; plane-wave simulation results are in Table~\ref{tab-other}. None of them holds the sheet as well as the walls at 10\% charge.

\textit{Static well matched to the space charge.} A harmonic well cancels the in-plane field of a sheet whose surface density falls as $[1-(2y/W)^2-(2z/L)^2]^{1/2}$. It holds the sheet at 1\% charge, where the fields are below $2\times10^7$~V/m. At 10\% it fails: the electrons stream along $y$, the sheet spreads, and the well then pushes it off the node. At full charge the fields cannot be held statically. A static field also cannot oppose the push of the focus during the pulse, which would need about 300~kV across $0.5$~mm.

\textit{Intensity minimum of the main pulse along $z$.} It acts like the walls but only while the pulse is strong, and the sheet lengthens again afterwards.

\textit{A larger sheet.} The electrons at the centre of a sheet of $176\times400~\mu$m$^2$ stay on the node even at full charge, because the in-plane field is an edge effect. The sheet is not confined, however: at full charge the central electrons extend over $459~\mu$m at the peak and their density has fallen about twentyfold, and the focal spot and pulse energy must cover the larger sheet.

\textit{Neutralizing ions.} A background of ions would cancel the in-plane field, but a rough estimate of the Coulomb encounters of the relativistic electrons with ions at the mean spacing gives a Landau excitation of order $0.1$ per electron per pulse, far above the $3\times10^{-8}$ from the Unruh effect.

\begin{table}[t]
\caption{Other methods, plane-wave simulations at $a=1.30$ (400 patches in the region analysed). Created: cycles before the peak. $L_{\rm peak}$ and exposure as in Table~\ref{tab-wall}; for the larger sheet they refer to the electrons starting in the central $16\times100~\mu$m$^2$.}
\label{tab-other}
\begin{ruledtabular}
\begin{tabular}{lcccc}
Method & Charge & Created & $L_{\rm peak}$ & Exposure \\
 &  &  & ($\mu$m) &  \\
\hline
Static well & 1\% & 135 & 93 & 0.999 \\
Static well & 10\% & 135 & 88 & 0.75 \\
Minimum along $z$ & 10\% & 45 & 104 & 0.993 \\
Minimum along $z$ & 100\% & 45 & 135 & 0.95 \\
Larger sheet & 10\% & 135 & 155 & 0.997 \\
Larger sheet & 100\% & 135 & 459 & 0.98 \\
\end{tabular}
\end{ruledtabular}
\end{table}

\section{Limits of these results}
\label{sec-limits}

The simulation represents the sheet by one layer of softened patches, uses one common frame for the mutual force and omits the thickness of the sheet. The walls enter only through their cycle-averaged force: their oscillating fields, their own magnetic field and their variation along $x$ and $y$ are left out. The focal profile is included to lowest order. Nothing beyond 4.5~ps after the peak has been computed. How the sheet is to be created within 1.5~ps of the peak is not addressed.

The Landau excitation left after the pulse is not resolved for the electrons that stay on the node. With the walls it comes out at ten to thirty quanta per electron at 10\% charge, far above the $3\times10^{-8}$ from the Unruh effect, but it does not converge with the grid (the median rises from 10 to 26 between 400 and 900 patches), so part or all of it is produced by the granularity of the patches as the two halves of the sheet stream through each other along $y$. The plane-layer simulations of Ref.~\cite{Wang2026}, which have smooth fields but no structure in $y$ and $z$, gave $10^{-19}$. Whether the streaming along $y$ leaves a real excitation is the main open question for the detector, and it needs a method with smooth fields in all three directions.

The amplifications of Table~\ref{tab-res} come from linear theory with a slowly varying envelope; they agree with the single-electron integrations but should be read as estimates.

\section{Conclusion}

A strong uniform magnetic field confines electrons across it but not along it, in a laser focus as in a Penning-Malmberg trap. For a dense electron sheet driven relativistically on a magnetically stabilized node, we find that the finite extent of the sheet matters more than its treatment as an infinite sheet suggests. The field of the sheet in its own plane lengthens it along $\vec B_0$ and, crossed with $\vec B_0$, moves its electrons off the node; at the charge proposed in Ref.~\cite{Wang2026} a sheet left to itself for 4.5~ps before the pulse receives about half of the drive.

Axial motion is harmful in itself. An electron that drifts along $\vec B_0$ is subject to a half-frequency parametric instability of the node in a band of drive strengths around 1.1, which a pulse peaking at 1.30 crosses twice. Electrons with more than about 10~keV of axial energy during the pulse are thrown off the node and heated to hundreds of keV. This limit, not the size of the field region, is the stricter requirement on the axial confinement, and it was not recognized in Ref.~\cite{Wang2026}.

Creating the sheet about 1.5~ps before the peak and holding it between two auxiliary beams that act as ponderomotive walls meets the requirement at 10\% of the charge: with walls of 10~keV, a few per cent of the main intensity, the sheet keeps its length within 15\% for the 6~ps simulated, every electron receives more than 99\% of the on-node drive, and none has more than 4~keV along the field. At full charge and a peak drive of 1.30, walls of 100~keV hold the sheet but 3\% of the electrons are lost to the instability. Lowering the peak drive to 1.0 removes the instability from the pulse: the full charge is then held without loss, and for the Unruh detector of Ref.~\cite{Wang2026} the yield is about three excitations per pulse at 59\% of the pulse energy; the wall beams, focused to $21~\mu$m, add less than 1\% to it. We regard this as the preferred design, subject to a re-examination of the detector at the lower drive.

The results reach beyond that application. First, the instability is generic. A drive that is symmetric under a shift by half its period modulates a parametrically stabilized oscillator at twice the drive frequency, and an oscillation at half the drive frequency is then not resonant. A perturbation that breaks this symmetry, here a drift along the field, adds a modulation at the drive frequency itself, for which the same oscillation is the principal parametric resonance. Where such a system is ramped through that frequency, as the node is on the rise and fall of a pulse, a drift of the particles should therefore be suspected as a source of heating and loss. Second, ponderomotive end caps provide axial confinement that can be switched on and off within picoseconds, acts at the place and time of the laser interaction, and needs little energy when the beams are tightly focused. They complement the electrostatic end caps of Penning-Malmberg traps and could hold or shape magnetized electron and positron plasmas in experiments with kilotesla fields \cite{Fujioka2013, Nakamura2018, BaillyGrandvaux2018, Weichman2022}, or keep a laser-heated electron population compact until a static trap takes over. Third, the sheet studied here, at a fifth of the Brillouin density and driven to relativistic quiver energies, is a regime of nonneutral plasma that neither conventional traps nor unmagnetized laser-plasma experiments reach, and in which space charge, magnetic confinement and the laser field act on the same picosecond timescale.

Three questions remain open: the confinement over the microsecond of the readout, including the transfer from the walls to a static well; the effect of the fast fields of wall beams that are no longer weak; and whether the streaming of the electrons along $y$ leaves an excitation of the Landau levels, which the present simulations cannot resolve. The last needs a description of the sheet with smooth fields in all three directions, and is the main step towards using magnetically held electron sheets as quantum detectors in intense laser fields.

\acknowledgments
C. W. is grateful to the Cruickshank Trust, Scotland, for financial support.


\begin{thebibliography}{99}

\bibitem{Dehmelt1990}
H. G. Dehmelt,
Experiments with an isolated subatomic particle at rest,
Rev. Mod. Phys. 62, 525 (1990).

\bibitem{Brown1986}
L. S. Brown and G. Gabrielse,
Geonium theory: Physics of a single electron or ion in a Penning trap,
Rev. Mod. Phys. 58, 233 (1986).

\bibitem{Paul1990}
W. Paul,
Electromagnetic traps for charged and neutral particles,
Rev. Mod. Phys. 62, 531 (1990).

\bibitem{Peil1999}
S. Peil and G. Gabrielse,
Observing the quantum limit of an electron cyclotron: QND measurements of quantum jumps between Fock states,
Phys. Rev. Lett. 83, 1287 (1999).

\bibitem{Hanneke2008}
D. Hanneke, S. Fogwell, and G. Gabrielse,
New measurement of the electron magnetic moment and the fine structure constant,
Phys. Rev. Lett. 100, 120801 (2008).

\bibitem{Fan2023}
X. Fan, T. G. Myers, B. A. D. Sukra, and G. Gabrielse,
Measurement of the electron magnetic moment,
Phys. Rev. Lett. 130, 071801 (2023).

\bibitem{Myers2026}
T. G. Myers, L. Soucy, B. A. D. Sukra, B. Sinha, and G. Gabrielse,
One-positron quantum cyclotron,
Phys. Rev. Lett. 137, 173001 (2026).

\bibitem{Malmberg1975}
J. H. Malmberg and J. S. deGrassie,
Properties of nonneutral plasma,
Phys. Rev. Lett. 35, 577 (1975).

\bibitem{Dubin1999}
D. H. E. Dubin and T. M. O'Neil,
Trapped nonneutral plasmas, liquids, and crystals (the thermal equilibrium states),
Rev. Mod. Phys. 71, 87 (1999).

\bibitem{Davidson2001}
R. C. Davidson,
{\it Physics of Nonneutral Plasmas}
(Imperial College Press, London, 2001).

\bibitem{Brillouin1945}
L. Brillouin,
A theorem of Larmor and its importance for electrons in magnetic fields,
Phys. Rev. 67, 260 (1945).

\bibitem{Danielson2015}
J. R. Danielson, D. H. E. Dubin, R. G. Greaves, and C. M. Surko,
Plasma and trap-based techniques for science with positrons,
Rev. Mod. Phys. 87, 247 (2015).

\bibitem{Amoretti2002}
M. Amoretti et al. (ATHENA Collaboration),
Production and detection of cold antihydrogen atoms,
Nature 419, 456 (2002).

\bibitem{Andresen2010}
G. B. Andresen et al. (ALPHA Collaboration),
Trapped antihydrogen,
Nature 468, 673 (2010).

\bibitem{Baker2021}
C. J. Baker et al. (ALPHA Collaboration),
Laser cooling of antihydrogen atoms,
Nature 592, 35 (2021).

\bibitem{Akbari2025}
R. Akbari et al. (ALPHA Collaboration),
Be$^+$ assisted, simultaneous confinement of more than 15000 antihydrogen atoms,
Nat. Commun. 16, 10106 (2025).

\bibitem{Anderson2023}
E. K. Anderson et al. (ALPHA Collaboration),
Observation of the effect of gravity on the motion of antimatter,
Nature 621, 716 (2023).

\bibitem{Shu2024}
K. Shu et al.,
Cooling positronium to ultralow velocities with a chirped laser pulse train,
Nature 633, 793 (2024).

\bibitem{Kibble1966}
T. W. B. Kibble,
Refraction of electron beams by intense electromagnetic waves,
Phys. Rev. Lett. 16, 1054 (1966).

\bibitem{Bucksbaum1987}
P. H. Bucksbaum, M. Bashkansky, and T. J. McIlrath,
Scattering of electrons by intense coherent light,
Phys. Rev. Lett. 58, 349 (1987).

\bibitem{Kapitza1933}
P. L. Kapitza and P. A. M. Dirac,
The reflection of electrons from standing light waves,
Proc. Cambridge Philos. Soc. 29, 297 (1933).

\bibitem{Freimund2001}
D. L. Freimund, K. Aflatooni, and H. Batelaan,
Observation of the Kapitza-Dirac effect,
Nature 413, 142 (2001).

\bibitem{Schwartz2019}
O. Schwartz, J. J. Axelrod, S. L. Campbell, C. Turnbaugh, R. M. Glaeser, and H. M\"uller,
Laser phase plate for transmission electron microscopy,
Nat. Methods 16, 1016 (2019).

\bibitem{Petrov2026}
P. N. Petrov, J. T. Zhang, J. J. Axelrod, P. K. Olshin, and H. M\"uller,
Crossed laser phase plates for transmission electron microscopy,
Nat. Commun. 17, 7199 (2026).

\bibitem{Danson2019}
C. N. Danson et al.,
Petawatt and exawatt class lasers worldwide,
High Power Laser Sci. Eng. 7, e54 (2019).

\bibitem{Mourou2006}
G. A. Mourou, T. Tajima, and S. V. Bulanov,
Optics in the relativistic regime,
Rev. Mod. Phys. 78, 309 (2006).

\bibitem{Esarey2009}
E. Esarey, C. B. Schroeder, and W. P. Leemans,
Physics of laser-driven plasma-based electron accelerators,
Rev. Mod. Phys. 81, 1229 (2009).

\bibitem{Gonsalves2019}
A. J. Gonsalves et al.,
Petawatt laser guiding and electron beam acceleration to 8 GeV in a laser-heated capillary discharge waveguide,
Phys. Rev. Lett. 122, 084801 (2019).

\bibitem{Aniculaesei2024}
C. Aniculaesei et al.,
The acceleration of a high-charge electron bunch to 10 GeV in a 10-cm nanoparticle-assisted wakefield accelerator,
Matter Radiat. Extremes 9, 014001 (2024).

\bibitem{DiPiazza2012}
A. Di Piazza, C. M\"uller, K. Z. Hatsagortsyan, and C. H. Keitel,
Extremely high-intensity laser interactions with fundamental quantum systems,
Rev. Mod. Phys. 84, 1177 (2012).

\bibitem{Cole2018}
J. M. Cole et al.,
Experimental evidence of radiation reaction in the collision of a high-intensity laser pulse with a laser-wakefield accelerated electron beam,
Phys. Rev. X 8, 011020 (2018).

\bibitem{Poder2018}
K. Poder et al.,
Experimental signatures of the quantum nature of radiation reaction in the field of an ultraintense laser,
Phys. Rev. X 8, 031004 (2018).

\bibitem{Bauer1995}
D. Bauer, P. Mulser, and W.-H. Steeb,
Relativistic ponderomotive force, uphill acceleration, and transition to chaos,
Phys. Rev. Lett. 75, 4622 (1995).

\bibitem{Kaplan2005}
A. E. Kaplan and A. L. Pokrovsky,
Fully relativistic theory of the ponderomotive force in an ultraintense standing wave,
Phys. Rev. Lett. 95, 053601 (2005).

\bibitem{Gonoskov2014}
A. Gonoskov, A. Bashinov, I. Gonoskov, C. Harvey, A. Ilderton, A. Kim, M. Marklund, G. Mourou, and A. Sergeev,
Anomalous radiative trapping in laser fields of extreme intensity,
Phys. Rev. Lett. 113, 014801 (2014).

\bibitem{Fujioka2013}
S. Fujioka et al.,
Kilotesla magnetic field due to a capacitor-coil target driven by high power laser,
Sci. Rep. 3, 1170 (2013).

\bibitem{BaillyGrandvaux2018}
M. Bailly-Grandvaux et al.,
Guiding of relativistic electron beams in dense matter by laser-driven magnetostatic fields,
Nat. Commun. 9, 102 (2018).

\bibitem{Weichman2022}
K. Weichman, A. P. L. Robinson, M. Murakami, J. J. Santos, S. Fujioka, T. Toncian, J. P. Palastro, and A. V. Arefiev,
Progress in relativistic laser-plasma interaction with kilotesla-level applied magnetic fields,
Phys. Plasmas 29, 053104 (2022).

\bibitem{Nakamura2018}
D. Nakamura, A. Ikeda, H. Sawabe, et al.,
Record indoor magnetic field of 1200 T generated by electromagnetic flux compression,
Rev. Sci. Instrum. 89, 095106 (2018).

\bibitem{Chang2011}
P. Y. Chang, G. Fiksel, M. Hohenberger, J. P. Knauer, R. Betti, F. J. Marshall, D. D. Meyerhofer, F. H. S\'eguin, and R. D. Petrasso,
Fusion yield enhancement in magnetized laser-driven implosions,
Phys. Rev. Lett. 107, 035006 (2011).

\bibitem{Wang2026}
C. H.-T. Wang, G. Gregori, R. Bingham, and A. Tarras,
Detecting the Unruh effect with Landau levels at a magnetically stabilized laser node,
arXiv:2612.04303 (2026).

\bibitem{Unruh1976}
W. G. Unruh,
Notes on black-hole evaporation,
Phys. Rev. D 14, 870 (1976).

\bibitem{Crispino2008}
L. C. B. Crispino, A. Higuchi, and G. E. A. Matsas,
The Unruh effect and its applications,
Rev. Mod. Phys. 80, 787 (2008).

\bibitem{Luo2025}
Z. Luo, Y. Li, X. Zhao, Z. Xie, Z. Tian, and Y. Lin,
Experimental demonstration of the timelike Unruh effect with a trapped-ion system,
Phys. Rev. Lett. 137, 230201 (2026).

\bibitem{Magnus1966}
W. Magnus and S. Winkler,
{\it Hill's Equation}
(Interscience, New York, 1966).

\bibitem{Rogers1988}
J. Rogers,
Detector for the temperaturelike effect of acceleration,
Phys. Rev. Lett. 61, 2113 (1988).

\end{thebibliography}
\end{document}